\documentclass[11pt,a4paper]{article}

\usepackage[T1]{fontenc}
\usepackage[english]{babel}
\usepackage{amsmath,amssymb,mathtools,bm}
\usepackage{graphicx}
\usepackage{color}
\usepackage[margin=2.5cm]{geometry}
\usepackage{setspace}
\usepackage[numbers,sort&compress]{natbib}
\usepackage[colorlinks=true,linkcolor=blue,citecolor=blue,urlcolor=blue]{hyperref}
\usepackage{soul}
\usepackage{physics}
\usepackage{subcaption}
\newcommand{\NK}[2][]{%
	\ifx\relax#1\relax%
	{\color{cyan}[[#2]]}%
	\else
	{\setstcolor{red}\color{cyan}[[\st{#1} | #2]]}%
	\fi
}

\newcommand{\E}{\mathbb{E}}
\newcommand{\ex}[1]{\left\langle #1\right\rangle}

\title{Self-referenced phase correction for coherent beam combining with tapped light}

\author{Mojdeh S. Najafabadi$^{1,*}$, Nikolay Kalinin$^{1}$, Luis L. S\'anchez-Soto$^{1,2,3}$, Gerd Leuchs$^{1,4,5}$\\[4pt]
	{\small $^1$Max-Planck-Institut f\"ur die Physik des Lichts, 91058 Erlangen, Germany}\\
	{\small $^2$Departamento de \'Optica, Facultad de F\'{\i}sica, Universidad Complutense, 28040 Madrid, Spain}\\
	{\small $^3$Institute for Quantum Studies, Chapman University, Orange, CA 92866, USA}\\
	{\small $^4$Department Physik, Friedrich-Alexander-Universit\"at Erlangen-N\"urnberg, 91058 Erlangen, Germany}\\
	{\small $^5$Department of Physics, University of Ottawa, Ottawa, Ontario K1N 6N5, Canada}\\
	{\small $^*$mojdeh.shikhali-najafabadi@mpl.mpg.de}}
\date{}

\begin{document}
	\maketitle
	
	\begin{abstract}
		Combining $N$ optical fields into a single mode is both a route to high-power lasers and the basic interference task of programmable photonic processors. In both cases, relative phase drift degrades the output. We study to what extent this drift can be corrected using only light tapped from the input fields. A Fourier-transform interferometer maps the phase of each input onto an intensity signal that measures its deviation from the collective array phase, without requiring an external reference. 
		
		We analyse this correction within a common multimode quantum framework that includes vacuum fluctuations and implements the correction through all-optical cross-Kerr interactions. The correction becomes increasingly advantageous as the phase noise and the photon number in the tapped fields increase. For arrays with $N\gtrsim20$ modes, the resulting efficiency is nearly independent of $N$.
		In the bright limit, quantum noise and tapping loss vanish and the residual deficit is set by a higher-order classical error that a correction linear in intensity cannot remove. With the $\pi/2$ shift used in phase contrast it scales initially as $\sigma^{4}/2$ for a phase-noise width $\sigma$ (the standard deviation of the relative phase fluctuations), compared with $\sigma^{2}$ without correction, and a smaller shift $\theta$ lowers it by a factor $\tan^{2}(\theta/2)$. In the all-optical version, self-phase modulation of the signal must be compensated.
	\end{abstract}
	
	\section*{Introduction}
	
	Photonic integrated circuits are a leading platform for scalable optical information processing and quantum computing~\cite{moody_2022_2022}. An $N$-mode interferometer is a unitary that can be built from two-mode beam splitters and phase shifters~\cite{reck_experimental_1994,clements_optimal_2016}, and such circuits underpin programmable linear-optical processors~\cite{carolan_universal_2015,wang_integrated_2020,shen_deep_2017,bogaerts_programmable_2020} and sampling machines such as boson sampling~\cite{aaronson_computational_2011,spring2013boson,crespi2013integrated,broome2013photonic,tillmann2013experimental} and Gaussian boson sampling~\cite{hamilton_gaussian_2017, zhong2020quantum, madsen2022quantum}. All of them rely on stable interference among many modes. Fabrication imperfections, thermal crosstalk, loss and phase drift change the intended transformation and degrade the output~\cite{mower_high-fidelity_2015,carolan_universal_2015,bogaerts_programmable_2020}. Therefore, keeping the relative phases fixed becomes harder as the mode number grows.
	
	Coherent beam combining (CBC) is a clean setting for this problem. The fields of $N$ input channels are combined constructively into one designated output mode, and the device is again an $N$-mode unitary. For ideally phased inputs all the power appears in the bright port and the other ports are dark, so any phase error shows up directly as lost output power. CBC is also of practical importance for power scaling: a single gain element cannot deliver very high power at near-diffraction-limited beam quality because of thermal distortion~\cite{zuo_high-power_2022,linslal_challenges_2022}, whereas many lower-power semiconductor or fibre sources can be combined~\cite{chinn1993review,botez1992high,fan_laser_2005,bai2019incoherent,honea2016advances,yang2017combining}. Coherent combining has been shown for semiconductor and solid-state arrays~\cite{shardlow_self-organised_2009,goodno_brightness-scaling_2007,creedon_high_2012} and for fibre arrays with up to more than one hundred channels~\cite{chang_first_2020}. Phase errors reduce the combining efficiency in filled-aperture schemes such as the one considered here, and the Strehl ratio in tilted-aperture arrays~\cite{strehl_theorie_1900,leger1987coherent,nabors_effects_1994}. In addition, for some future application a small phase variance, as close as possible to the variance of a coherent state may well be desirable.
	
	Phase stabilization is either passive (common-resonator locking, evanescent coupling, self-organization, nonlinear interactions~\cite{corcoran1991operation,kono2000coherent,youmans1984phase,huo2004fundamental,shirakawa2002coherent,bruesselbach2005self,moyer1988beam,sumida19948}) or active, with photodetection, electronic processing and phase actuation limited by the control bandwidth~\cite{hou_deep-learning-based_2019,tunnermann_deep_2019,linslal_challenges_2022,thomas_physics_2025,xiong_numerical_2024}. The standard quantum limit of coherent beam combining was first derived for Fourier-transform-based phase locking with ideal feedback correction~\cite{muller_standard_2019}. In practice, the phase information is obtained by tapping a small fraction of each beam~\cite{fan_laser_2005,usuga2010noise,brignon2013coherent}, and the correction is then applied to the remainder. This raises the question of how well such a tap-and-correct scheme performs once the cost of the tap is included, and whether the measurement can be replaced by an
	all-optical interaction~\cite{Najafabadi2026}. Because the tapped photons are lost from the combined output and the phase information they carry is limited by quantum noise, the answer depends on a trade-off that only a treatment including the quantum fluctuations of fields can resolve.
	
	The sensor we use is a discrete version of Zernike's phase-contrast method~\cite{zernike_1942}: the collective (zero-order) mode of the tapped fields serves as the reference, and a phase shift applied to it converts phase deviations into intensity. Zernike phase contrast has recently been proposed for phase sensing in large fibre-laser arrays~\cite{xiong_numerical_2024}, and the quantum limit with ideal feedback is known~\cite{muller_standard_2019}. Here we include the photons spent in the tap and the shot noise of the sensor in one quantum model, replace detection and electronics by a cross-Kerr feed-forward, and derive closed-form expressions for the optimal tap, for the threshold above which tapping pays off, and for the residual deficit.
	
	We consider $N$ coherent modes of equal mean photon number $\bar n=|\alpha|^2$. The initial operator for the field in mode $j$ can be written as $\hat a_j = \alpha e^{i\psi_j} + \delta\hat a_j$, where $\alpha$ is the common coherent amplitude before the phase errors are applied, $\psi_j$ is the phase error of mode $j$, and $\delta \hat a_j= \hat a_j-\langle \hat a_j \rangle$ denotes the quantum properties, here the vacuum fluctuations. The phase errors are assumed to be independent and Gaussian distributed $\psi_j\sim\mathcal N(0,\sigma^2)$.  In an array of independently running lasers, the phase of each laser drifts arbitrarily far away with time. We, however, consider relatively small phase deviations ($\sigma < 1$). 	This corresponds to a case where lasers are loosely locked together with a different mechanism, which however is not fast or precise enough or otherwise not suitable for the final single-pulse corrections. For example, such limited corrections may be required in high-power lasers where nonlinear effects in rare powerful shots disturb phase locking in an unpredictable way. 	We divert a fraction $R=1-T$ of every input into an ancillary branch. A discrete Fourier transform, a $\pi/2$ phase shift applied to the collective mode, and an inverse transform map the phase deviation of each input from the collective array phase onto an intensity signal.  These ancillary beams are then used to correct the phases of the main beams, either electronically (Fig.~\ref{fig:schemes}b), or optically via {the} cross-Kerr effect (Fig.~\ref{fig:schemes}c). We investigate the performance of this general tapped-light architecture and determine the parameter regimes in which phase 	correction compensates for the power lost through tapping. 
	
	The remainder of the paper is organised as follows. We first introduce the multimode input model and derive the intensity obtained by direct combining. We then describe the phase-to-intensity conversion based on the Fourier-transform interferometer and discuss {all-optical} cross-Kerr correction. We then present the numerical result, derive closed-form expressions for the optimal operating point, and discuss when tapping pays off. We also examine the choice of the phase shift in the sensor and the self-phase modulation of the signal, and estimate the requirements of an integrated implementation. Finally, we discuss the practical limitations of the correction schemes. 
	\section*{Results}
	
	\subsection*{Direct combining sets the benchmark}

\begin{figure}
		\centering
		\includegraphics[width=\linewidth]{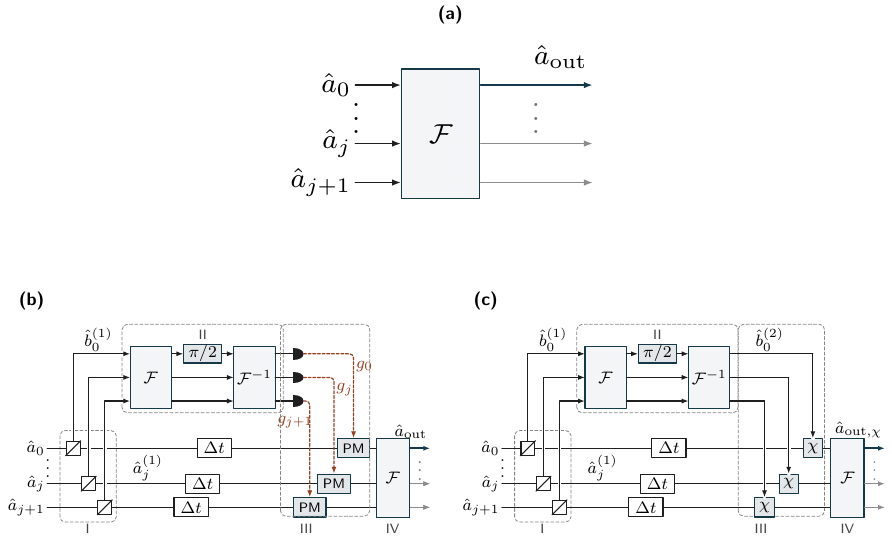}
		\caption{\textbf{Coherent beam combining with and without measuring the error signals.}
			\textbf{a)}~Direct combining with a Fourier multiport $\mathcal F$.
			\textbf{b)}~Scheme~I. Stage~I: each input $\hat a_j$ is split on a beam splitter into a signal mode $\hat a_j^{(1)}$ (transmittance $T$) and a tapped mode $\hat b_j^{(1)}$ (reflectance $R=1-T$). Stage~II: the tapped modes pass through $\mathcal F$, a $\pi/2$ shift on the collective mode, and $\mathcal F^{-1}$. Stage~III: photodetection of the ancillary outputs drives phase modulators (PM) in the signal arms, with delays $\Delta t$ and amplifier gains $g_j$ (amplifiers not shown). Stage~IV: the phase-corrected signal modes are combined by $\mathcal F$ into the collective output mode.
			\textbf{c)}~Scheme~II. Stages~I and~II as in \textbf{b}; in Stage~III each ancillary mode $\hat b_j^{(2)}$ shifts the phase of its signal mode through a cross-Kerr interaction; Stage~IV as in \textbf{b}.}
		\label{fig:schemes}
	\end{figure}

    In direct combining, Fig.~\ref{fig:schemes}a, a Fourier multiport combines the $N$ inputs into the bright mode $\hat a_{\rm out}=N^{-1/2}\sum_j\hat a_j$, the output port that collects all the power when the inputs are in phase. We write $\hat n_{\rm out}=\hat a_{\rm out}^\dagger\hat a_{\rm out}$ for its photon number, $\ex{\cdot}$ for the quantum expectation value at a fixed realization of the phases,  and $\E_\psi[\cdot]$ for the average over the classical phase errors. The combining efficiency is the mean output photon number divided by its ideal value $N\bar n$, the total photon number of the inputs,
\begin{equation}
\eta = \frac{\E_\psi\ex{\hat n_{\rm out}}}{N\bar n}=\frac1N+\Bigl(1-\frac1N\Bigr)e^{-\sigma^2},
\label{eq:direct}
\end{equation}
as derived in Methods.  The first term is the incoherent part: each input spreads its power evenly over the $N$ output ports, so a fraction $1/N$ reaches the bright mode whatever its phase. The second term is the interference of the $N(N-1)$ pairs of inputs, each weighted by the mutual coherence $\E_\psi[e^{i(\psi_j-\psi_k)}]=e^{-\sigma^2}$, since the phase difference of two inputs has variance $2\sigma^2$. In-phase inputs, $\sigma=0$, give $\eta=1$, and for $\sigma\to\infty$, when the phases are fully random, $\eta\to1/N$. For $N\gg1$ the efficiency tends to $e^{-\sigma^2}$ and no longer depends on $N$. Every correction is judged against Eq.~\eqref{eq:direct}. We quantify performance by the intensity deficit relative to ideal combining,
\begin{equation}
G\equiv 1-\frac{\E_\psi\ex{\hat n_{\rm out}}}{N\bar n},
\label{eq:deficit}
\end{equation}
and correction is useful only if it lowers $G$ below the value $G_{\rm dir} = (1-1/N)(1-e^{-\sigma^2})$ of direct combining, which is $G_{\rm dir}\simeq(1-1/N)\sigma^2$ for small $\sigma$.
		
	\subsection*{General self-referencing approach}
	
	The general self-referencing approach to correct for the phase fluctuation in $N$ channels is shown in Fig.~\ref{fig:schemes}b. Here, an intensity fraction $R$ is tapped off each channel at Stage~I into auxiliary modes $\hat b_j$. Then, in Stage~II, a linear transformation is applied to the auxiliary modes so that the output intensity represents the phase deviation of the corresponding channel. The Stage~III uses this intensity information to individually correct phases of the main power-bearing channels. Thereafter, in Stage~IV the main channels are combined with a Fourier transform, similar to the baseline. The scheme can be operated in a clean feed-forward regime, and therefore it has no closed-loop stability limit and in principle also no bandwidth limit.
	
	The implementation of Stage~III offers a design choice between electronic and a fully-optical correction. The former typically consists of a detector, an electronic amplifier, and a phase modulator for each channel, for example, a Pockels cell. The signal from the detector is passed to the phase modulator with a variable gain $g_j$ to maximize the efficiency. The advantages of this approach are standard components and arbitrary gain values, which make it possible to work with weak signals. Moreover, it is in principle possible to implement nonlinear gain function to better compensate larger deviations. The disadvantages of the electronic correction scheme are limited detector efficiency and speed, as well as the potentially  bulky equipment. The fully-optical scheme does not rely on conversion of the intensity signal to the electronic domain; instead, the optical power itself is used to correct the phases of the main channels. A direct implementation of this is the cross-Kerr effect, as shown in Fig.~\ref{fig:schemes}c. In this case, the gain value is selected by the product of the nonlinearity coefficient $\chi$ and the interaction time $\tau$. This approach simplifies the system, which could then be implemented, for example, on-chip, although it could be difficult to achieve the required nonlinearity or interaction time.
	
	In both of the approaches, vacuum modes entering the system via the beamsplitters on Stage~I do not allow for the perfect phase correction on Stage~III. In the electronic approach, this itself manifests in shot noise directly observable at the detectors. In the fully-optical scheme, intensity uncertainty in the auxiliary modes leads to additional noise at the nonlinear interaction step. The two schemes are equivalent. Because the Kerr interaction is diagonal in the photon-number basis of the ancilla, tracing out the ancilla after the interaction leaves the signal in the same state as an ideal photon-number measurement of the ancilla followed by a phase shift $\chi\tau n$ of the signal, where $n$ is the measured count. Our results therefore hold for the electronic scheme with unit detection efficiency and a linear gain $g_j\propto\chi\tau$, and we describe both schemes with one model. A real Kerr medium also produces self-phase modulation of the signal, which has no counterpart in the electronic scheme; we treat it separately at the end of the Results.
	
	\subsection*{Phase-to-intensity conversion from tapped light}
	
	Each input is mixed with a vacuum mode $\hat b_j$ on a beam splitter, $\hat a_j^{(1)}=\sqrt T\hat a_j+i\sqrt R\hat b_j$ and $\hat b_j^{(1)}=i\sqrt R\hat a_j+\sqrt T\hat b_j$. The tapped modes enter the sensor of Fig.~\ref{fig:schemes}b. After the Fourier transform, the $\pi/2$ shift on the collective mode and then applying an inverse Fourier transform, each tapped field reads as $\hat b_j^{(2)}=\hat b_j^{(1)}+\frac{i-1}{N}\sum_m\hat b_m^{(1)}$. The $\pi/2$ shift maximizes the slope of the response. The response still contains a quadratic term, which sets the residual deficit in the bright limit; a general shift $\theta$ is treated at the end of the Results. We assume equal path lengths in the sensor; a path-length error changes the effective shift, and for a shift of $0$ or $\pi$ the response is quadratic and carries no linear phase information.
	
	The classical photon number in ancillary mode $j$ is exactly
	\begin{equation}
		n_{b,j}^{(0)} = \expval{\hat b_j^{\dagger (2)} \hat b_j^{(2)}} =  R\bar n\,\bigl|e^{i\psi_j}+(i-1)\mu_\psi\bigr|^2,\qquad
		\mu_\psi=\frac1N\sum_{m=0}^{N-1}e^{i\psi_m}.
		\label{eq:nb}
	\end{equation}
	Taking mode~0 as reference, the error signal $\Delta_j\equiv n_{b,j}^{(0)}-n_{b,0}^{(0)}$ is, for small phase deviations ($\mu_\psi\simeq1$),
	\begin{equation}
		\Delta_j\simeq 2R\bar n\,(\psi_j-\psi_0).
		\label{eq:error}
	\end{equation}
	The collective mode acts as an optical phase reference built from the inputs themselves, so no external reference is needed. The exact expression for any amplitude of the classical phase $\psi_j$ is given in Methods.
	
	\subsection*{All-optical cross-Kerr correction}
	We denote the photon-number operators of the signal and ancillary modes after the sensing network by 
	\[
	\hat n_{a,j}^{(1)} = \hat a_j^{(1)\dagger}\hat a_j^{(1)}, \qquad 
	\hat n_{b,j}^{(2)}=  \hat b_j^{(2)\dagger}\hat b_j^{(2)}.
	\]
	
	In Stage~III every ancillary mode shifts the phase of its signal mode through $\hat H_{\rm K} = \hbar\chi \sum_j\hat n_{a,j}^{(1)} \hat n_{b,j}^{(2)}$.
	Since $\hat n_{b,j}^{(2)}$ is conserved, the signal acquires an operator-valued phase,
	$\hat a_{j,\chi}^{(1)}=\hat a_j^{(1)}\exp[-i\chi\tau\,\hat n_{b,j}^{(2)}]$.
	Splitting $\hat n_{b,j}^{(2)}=n_{b,j}^{(0)}+\delta\hat n_{b,j}$ into the classical part of Eq.~\eqref{eq:nb} and quantum fluctuations,
	the residual phase of mode $j$ relative to mode~0 is
	\begin{equation}
		\Delta\hat\psi_{j}=\underbrace{(\psi_j-\psi_0)-\chi\tau\bigl(n_{b,j}^{(0)}-n_{b,0}^{(0)}\bigr)}_{\text{classical}}\;-\;\underbrace{\chi\tau\bigl(\delta\hat n_{b,j}-\delta\hat n_{b,0}\bigr)}_{\text{ancillary photon-number noise}}.
		\label{eq:residual}
	\end{equation}
	Complete cancellation of the classical part would need $\chi\tau=(\psi_j-\psi_0)/(n_{b,j}^{(0)}-n_{b,0}^{(0)})$, which depends on the phase realization and on the mode pair. A single $\chi\tau$ therefore cannot cancel the error for all realizations. In the classical small-phase regime the best choice is $\chi\tau=1/(2R\bar n)$, which compensates exactly the linear term. Higher-order classical terms and the photon-number noise remain. The optimal $\chi \tau$ departs from this value in two ways. For larger phase noise  the detector slope is reduced by $|\mu_\psi|\simeq e^{-\sigma^{2}/2}$, so a larger $\chi \tau$ is required. At low photon number, the phase estimate is dominated by shot noise, and a smaller $\chi\tau$ avoids imprinting this noise on the signal, i.~e. overcorrection. Their relative weight is the central trade-off: reducing the classical mismatch needs a large $R\bar n$, which costs signal photons, while a small $R\bar n$ makes the correction noisy.
	
	The classical part of the output photon number is
	\begin{equation}
		n^{(0)}_{{\rm out},\chi}=T\bar n\Bigl[1+\frac2N\sum_{j<k}\cos\Delta\psi^{(0)}_{jk,\chi}\Bigr],
		\label{eq:nclassical}
	\end{equation}
	where $\Delta\psi^{(0)}_{jk,\chi}=\psi_j-\psi_k-\chi\tau(n_{b,j}^{(0)}-n_{b,k}^{(0)})$. The corresponding deficit is
	\begin{equation}
		G^{(0)}=(1-T)+\frac{4T}{N^2}\sum_{j<k}\E_\psi\Bigl[\sin^2\frac{\Delta\psi^{(0)}_{jk,\chi}}{2}\Bigr],
		\label{eq:Gclassical}
	\end{equation}
	so tapping costs $1-T$ directly and gains through the second term. For $T=1$ no light reaches the ancilla, the Kerr interaction does nothing, and the direct-combining deficit $G_{\rm dir}$ is recovered. Tapping is beneficial when the classical improvement exceeds both the tapping loss and the quantum penalty $-\E_\psi\ex{\delta\hat n_{{\rm out},\chi}}/(N\bar n)$, where $\delta\hat n_{{\rm out},\chi}$ is the quantum part of the output photon number defined in Methods; the corresponding term vanishes for direct combining. This is the general condition that the numerical results below test.
	
	As $\bar n \to \infty$, the optimal tap tends to $R\to0$ and the optimal gain approaches the linear cancellation condition $2R\bar n|\mu_\psi|\chi\tau=1$. Equation~\eqref{eq:Gclassical} then becomes
	\begin{equation}
		G^{\bar n \to \infty} = \frac{N(N-1)}{2N^2}\sigma^4 + \mathcal O(\sigma^6),
		\label{eq:Ginfinity}
	\end{equation}
	where $\sigma$ is the standard deviation of the classical input phase noise. See supplementary for the proof. The remaining loss stems from nonlinear terms in Eq.~\eqref{eq:nb}, as only the linear part is corrected. Equation~\eqref{eq:Ginfinity} holds for the $\pi/2$ shift; a smaller shift lowers this floor, as shown at the end of the Results.
		
	\subsection*{When does correction pay off?}
	
	\begin{figure}[t]
		\centering
		
		\begin{subfigure}[t]{0.49\textwidth}
			\centering
			\includegraphics[width=.80\linewidth]{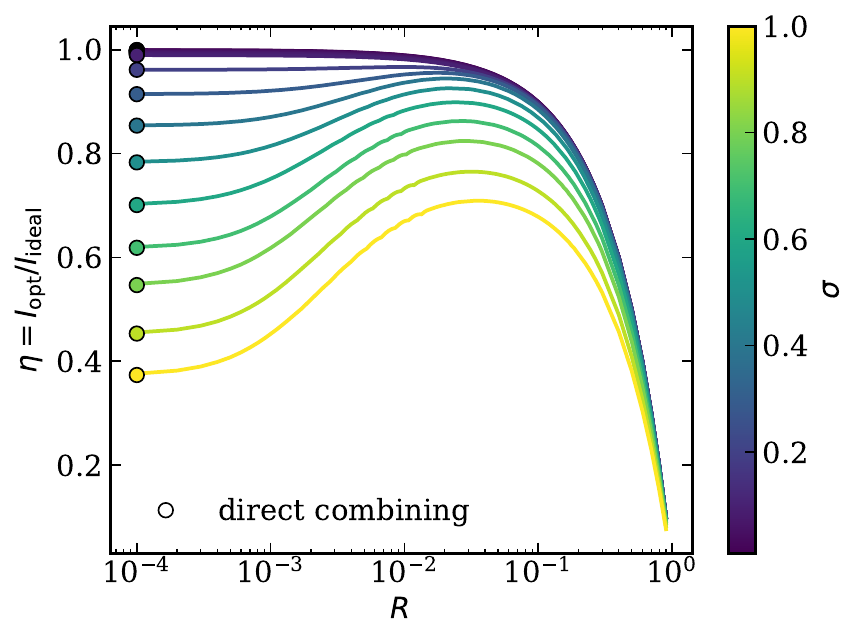}
			\caption{}
			\label{fig:panel-a}
		\end{subfigure}
		\hfill
		\begin{subfigure}[t]{0.49\textwidth}
			\centering
			\includegraphics[width=.80\linewidth]{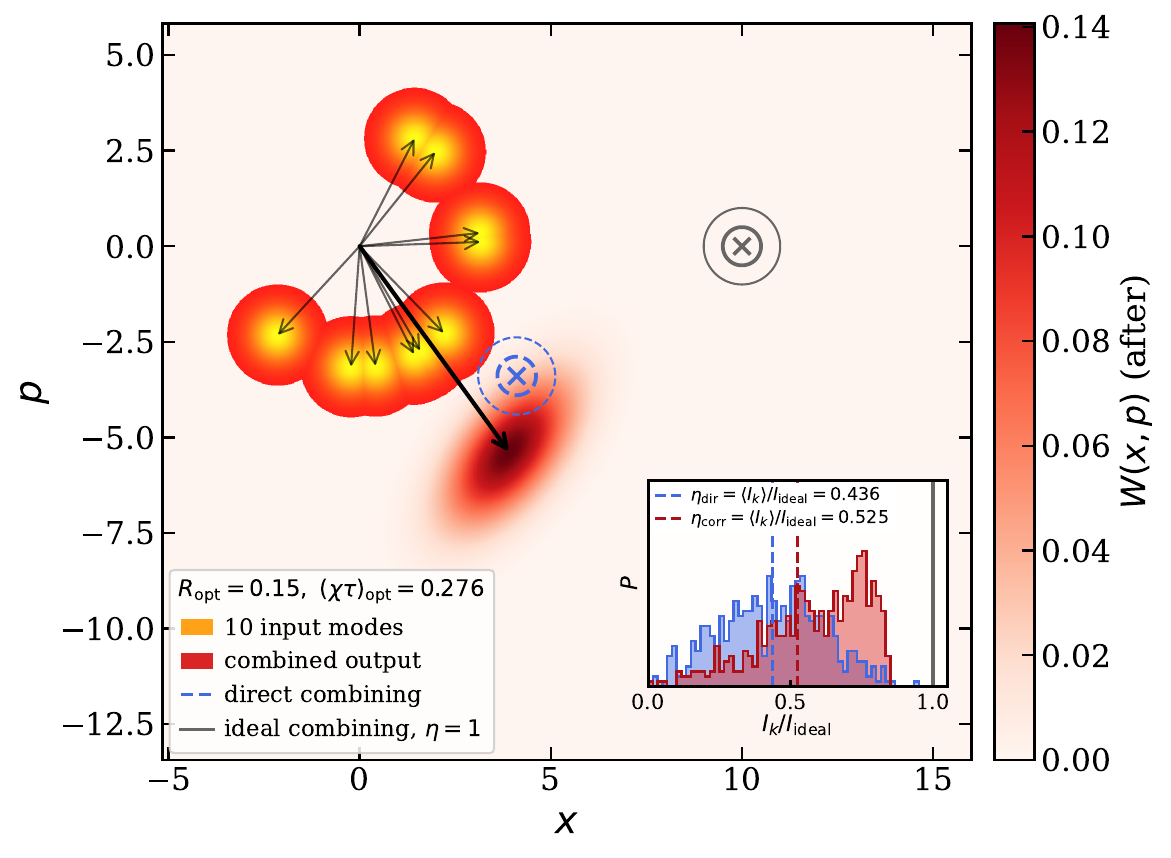}
			\caption{}
			\label{fig:panel-b}
		\end{subfigure}
		
		\vspace{2mm}
		
		\begin{subfigure}[t]{0.49\textwidth}
			\centering
			\includegraphics[width=\linewidth]{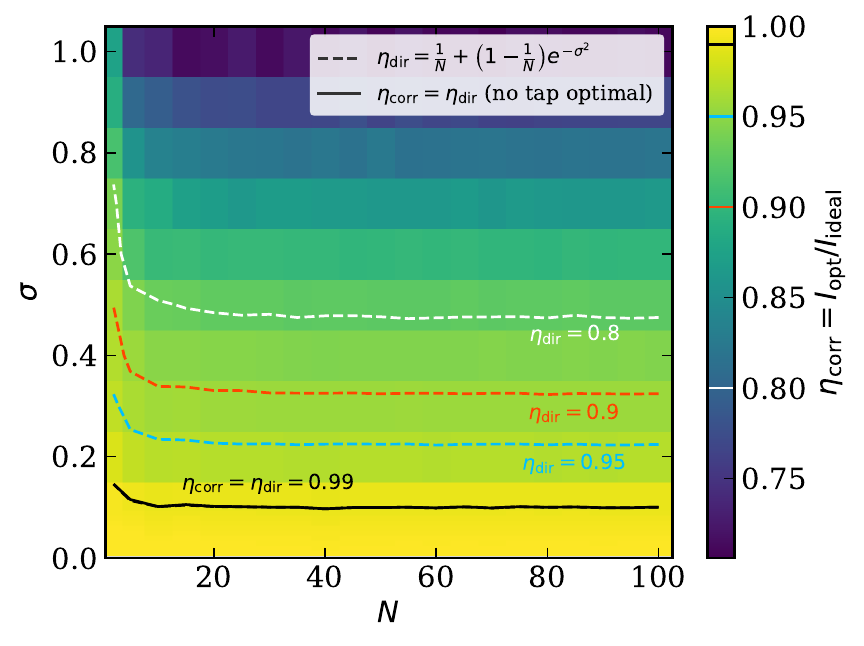}
			\caption{}
			\label{fig:panel-c}
		\end{subfigure}
		\hfill
		\begin{subfigure}[t]{0.49\textwidth}
			\centering
			\includegraphics[width=\linewidth]{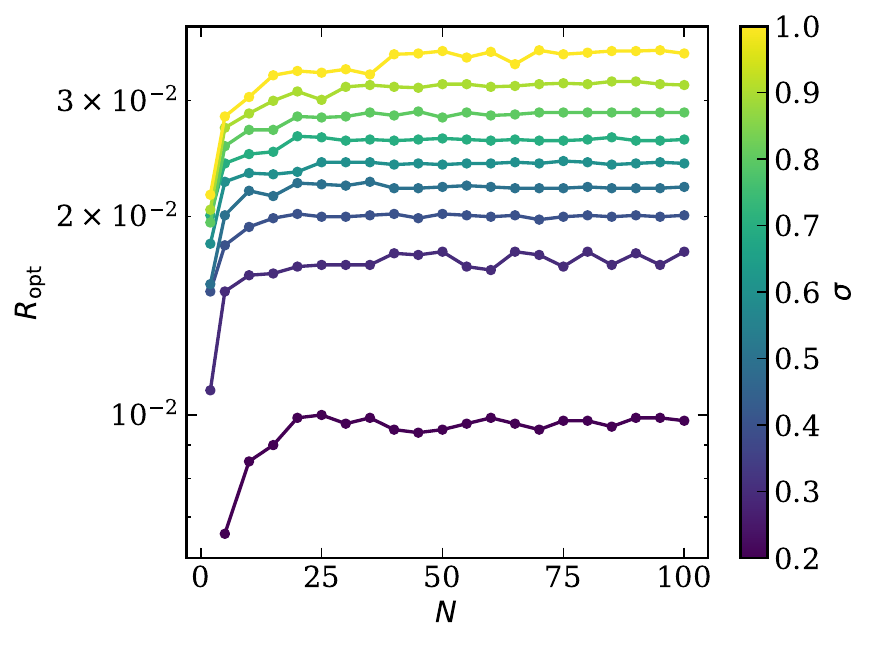}
			\caption{}
			\label{fig:panel-d}
		\end{subfigure}
		
		\caption{(a) Combining efficiency $\eta = I_{\rm opt}/I_{\rm ideal}$ for $N=50$ beams of $\bar n=500$ photons versus the tap fraction $R$ for a 
			range of phase noise $\sigma$ with $I_{\rm opt}$ maximised over the interaction strength $\chi \tau$ at each $R$; circles give direct combining $R=0$. (b) Phase-space picture
			of corrected combining for $N=10$, $\bar n=10$, $\sigma=1$ at $R_{\rm opt}=0.15$, $\chi\tau=0.28$. The inset resolves the efficiency shot by shot and shows the distribution of $I_k/I_{\rm ideal}$.  
			(c) Efficiency $\eta $ of Kerr-corrected combining as a function of $N$ and $\sigma$ for $\bar n=500$, with $I_{\rm opt}$ maximised over both $R$ and $\chi \tau$ (colour map).
			Dashed contours indicate the direct combining efficiency $\eta_{\mathrm{dir}}$, Eq.~\ref{eq:direct}, the contour levels are also marked on the colour bar.
			Solid contour indicates where $R_{\rm opt}=0$ and $\eta_{\rm corr}=\eta_{\rm dir}$. (d) Optimal tapped fraction $R_{\rm opt}$ versus $N$ for different $\sigma$ at $\bar n=500$. For $\sigma\le0.1$, $R_{\rm opt}=0$ for all $N$.}
		\label{fig:chi_T_eta_vs_N}
	\end{figure}
	
	Figure~\ref{fig:chi_T_eta_vs_N}(a) shows the optimized combined efficiency $\eta=I_{\rm opt}/I_{\rm ideal}$ versus the tap fraction $R$ for a range of phase noise $\sigma$ with $I_{\rm opt}$ optimized over the interaction strength $\chi \tau$ at each $R$ compared with the direct combining with ($R=0$) indicated with circles. As one can see, for small $\sigma$, tapping gives little 
	or no advantage and the optimum $R=0$. For larger $\sigma$, a suitable 
	$(R, \chi \tau)$ lifts the output above the direct-combining value. At the optimum the intensity reaches about $0.71$ of the ideal for $\sigma=1$, against $0.38$ for direct combining.
	
	The phase-space Wigner distribution $W(x,p)$ of corrected combining for  a particular case, is shown in Fig.~\ref{fig:chi_T_eta_vs_N}(b). In direct combining, the beams interfere only partially, so the output carries $\eta_{\rm dir}=0.44$ of the ideal intensity. With the optimal tap $R_{\rm opt}=0.15$, the correction raises this to $\eta_{\rm corr}=0.52$; meaning the main output amplitude moves towards the ideal coherent state at $\sqrt{N\bar n}=10$. The gain is limited because the tap also removes $15\%$ of the light and because the ancilla carries only $R\bar n \approx1.5$ photons per mode, whose photon-number noise becomes a random error of the correcting phase. The inset resolves the efficiency shot by shot. It shows the distribution of $I_k/I_{\rm ideal}$, where $I_k$ is the output intensity of the 
	$k$-th realisation of the phase and vacuum noise ($k=1, \dots,K$ with $K=10^{4}$), so that $\eta=\langle I_k\rangle/I_{\rm ideal}$. Without correction, the single-shot intensity is spread broadly around its mean. With correction, the whole distribution shifts toward higher intensity, with most realisations between $0.4$ and $0.8$ of the ideal value, but at this mean photon number value, the two distributions still overlap strongly and no realisation reaches the ideal intensity. 
	
	Figure~\ref{fig:chi_T_eta_vs_N}(c) shows the optimised efficiency as a function of the number of modes and of the phase noise for $\bar n=500$.
	For $N\gtrsim 20$, both $\eta_{\rm dir}$ and $\eta_{\rm corr}$ become essentially independent of $N$. The direct combining efficiency approaches $e^{-\sigma^{2}},$ so its contours become horizontal, and the corrected efficiency saturates likewise.
	The correction therefore does not degrade as more modes are added.
	Figure~\ref{fig:chi_T_eta_vs_N}(d) shows the corresponding optimal tap, which also saturates for $N\gtrsim 20$. As one can see, $R_{\rm opt}$ ranges from about $1\%$ at $\sigma=0.2$ to $3.5\%$ at $\sigma=1$. It increases with $\sigma$, since larger phase corrections make shot noise impact on corrections stronger. A larger tap gives the ancilla more photons and hence a less noisy correcting phase.

	
	\begin{figure}[ht!]
		\centering
		\begin{subfigure}[t]{0.49\linewidth}
			\centering
			\includegraphics[width=\linewidth]{
				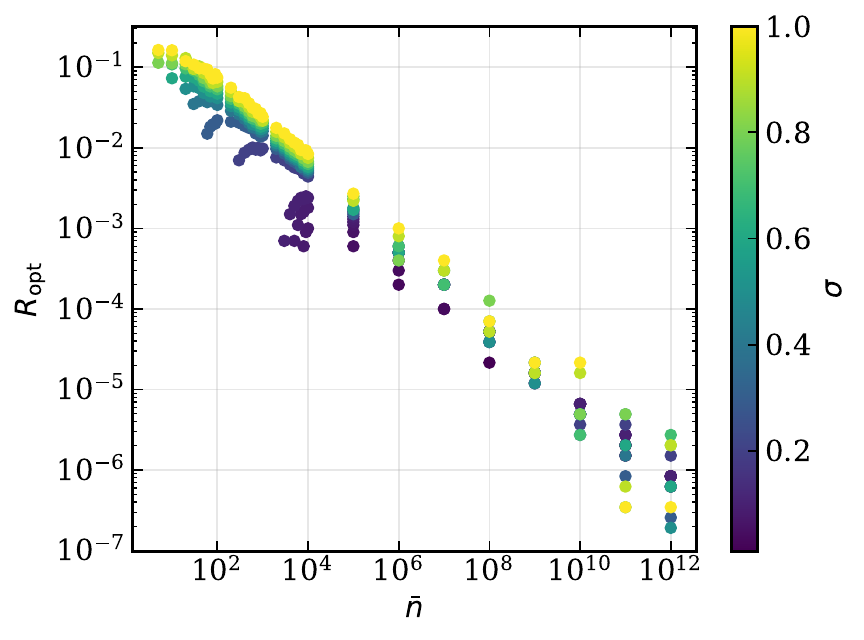
			}
			\caption{}
			\label{fig:chi-R-n-a}
		\end{subfigure}
		\hfill
		\begin{subfigure}[t]{0.49\linewidth}
			\centering
			\includegraphics[width=\linewidth]{
				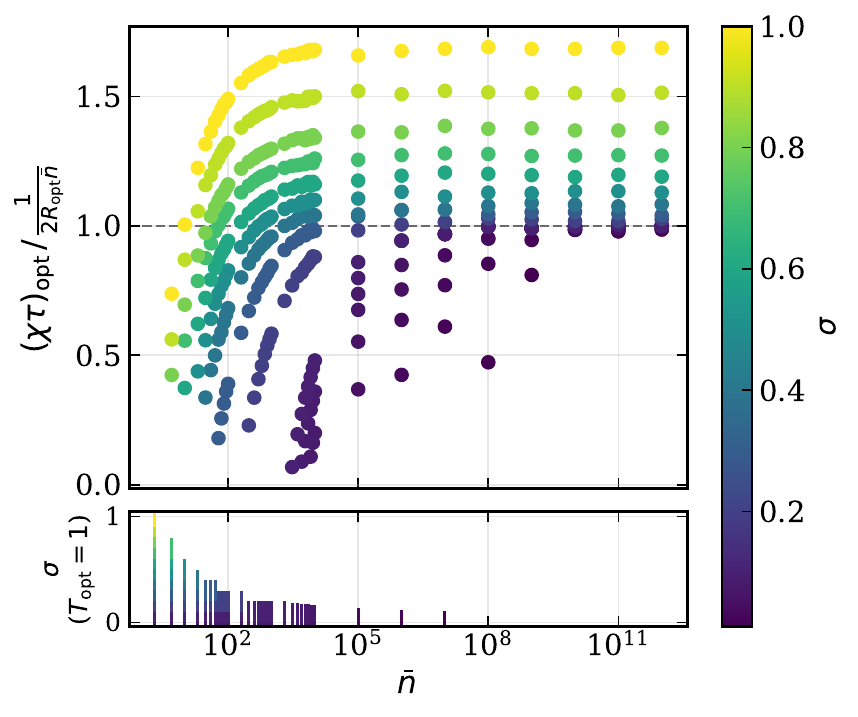
			}
			\caption{}
			\label{fig:chi-R-n-b}
		\end{subfigure}
		
		\vspace{2mm}
		
		\begin{subfigure}[t]{0.49\linewidth}
			\centering
			\includegraphics[width=\linewidth]{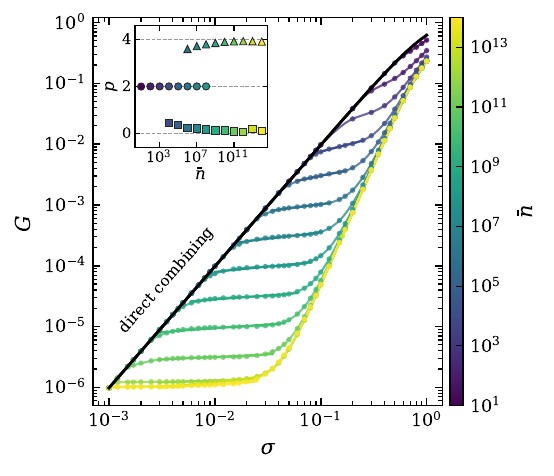}
			\caption{}
			\label{fig:G-res-a}
		\end{subfigure}
		\hfill
		\begin{subfigure}[t]{0.49\linewidth}
			\centering
			\includegraphics[width=\linewidth]{
				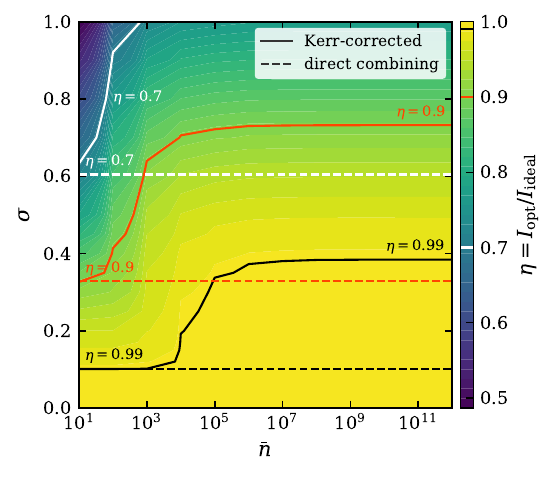
			}
			\caption{}
			\label{fig:G-res-b}
		\end{subfigure}
		
		\caption{ (a)~Optimal tapped fraction $R_{\rm opt}$ versus $\bar n$ for $N=50$, colours give phase noise $\sigma$. (b)~Optimal interaction strength $(\chi\tau)_{\rm opt}$ 
			normalised by the linear cancellation condition $1/(2R_{\rm opt}\bar n)$  versus mean photon number $\bar n$. The lower strip marks the $(\bar n, \sigma)$ at
			which the optimum is no tap, $R_{\rm opt}=0$; there the normalization diverges and the points are omitted. 
			(c)~ Residual gap $G=1-\eta$ versus phase noise $\sigma$, one curve per mean photon number $\bar n$. 
			(d)~ Combining efficiency $\eta$ versus $\bar n$ and $\sigma$, and $I_{\mathrm{opt}}$ maximised over the tapped fraction $R$ and the interaction strength $\chi \tau$.
			Colour map and solid contours give the Kerr-corrected result, dashed contours direct combining, $\eta_{\rm dir}$; matching colours pair the same $\eta$.
		}
		\label{fig:combined-R-chi-G-results}
	\end{figure}
	Figure~\ref{fig:combined-R-chi-G-results}(a) to (b) shows the optimal operating point versus photon number and phase fluctuation amplitude. The tapped fraction,
	Fig.~\ref{fig:combined-R-chi-G-results}(a), decreases from $R_{\rm opt}\approx0.1$--$0.16$ at $\bar n\approx10$ to below $10^{-5}$ at $\bar n\gtrsim10^{10}$, and at fixed
	$\bar n$ it grows with $\sigma$. Both dependences follow from a single trade-off. A larger tap fraction $R$ removes more power from the signal arms but yields a better phase measurement; the optimum sits where the two effects balance. The quality of the measurement is set by the slope of the error signal relative to its noise. From Eq.~\eqref{eq:error} the slope is $2R\bar n\,|\mu_\psi|,$
	because each mode is read against the combined field of all modes, whose amplitude the phase noise reduces to $|\mu_\psi|\simeq e^{-\sigma^{2}/2}$. The shot noise on the same signal grows only as $\sqrt{R\bar n}$. The phase error left after full linear correction therefore has variance $v=e^{\sigma^{2}}/(4R\bar n)$ per mode, which falls as the tap is opened and rises with the phase noise. The deficit is then $G\simeq R+(1-1/N)\,v$, the sum of a term that grows with $R$ and one that falls as $1/R$. Minimising it gives 
	\[
	R_{\rm opt }\simeq\frac{1}{2}\sqrt{\frac{1-1/N}{\bar n}}\;e^{\sigma^2/2},
	\]
	where the two contributions are equal.
	This leads to two consequences. The tapped fraction falls as $1/\sqrt{\bar n}$, while the tapped photon number $R_{\rm opt} \bar n$ grows as $\sqrt{\bar n}$. The brighter
	beams need a smaller share of light, but more photons in the ancilla. And $R_{\rm opt}$ grows with $\sigma$, since a larger phase spread weakens the reference and a larger tap is needed to restore the same sensitivity.
	
	This estimate assumes that the linear term is cancelled in full, which is right only once $R_{\rm opt}\bar n$ is large. At $\sigma=0.2$ and $\bar n=500$ it gives $R_{\rm opt}=2.3\%$, whereas Fig.~\ref{fig:chi_T_eta_vs_N}(d) shows about $1\%$. With a noisy measurement the best correction is a fraction $c$ of the measured phase. The choice $c=\sigma^{2}/(\sigma^{2}+v)$ leaves a residual variance $\sigma^{2}v/(\sigma^{2}+v)$ per mode, so that for small $\sigma$
		\begin{equation}
			G(R)\simeq R+\Bigl(1-\frac1N\Bigr)\frac{\sigma^{2}}{1+aR},\qquad a=4\bar n\sigma^{2}e^{-\sigma^{2}}.
			\label{eq:Gwiener}
		\end{equation}
		Its minimum lies at
		\begin{equation}
			R_{\rm opt}=\frac{\sqrt{(1-1/N)\sigma^{2}a}-1}{a},\qquad
			G_{\rm opt}=2\sqrt{\frac{(1-1/N)\sigma^{2}}{a}}-\frac1a,\qquad
			c_{\rm opt}=1-\frac{1}{\sqrt{(1-1/N)\sigma^{2}a}},
			\label{eq:Ropt_wiener}
		\end{equation}
		which reduces to the previous expression for large $a$. For $\sigma=0.2$ and $\bar n=500$ it gives $R_{\rm opt}=0.96\%$ and $G_{\rm opt}=3.2\times10^{-2}$, in agreement with the exact optimum of Methods, $G=3.2\times10^{-2}$ at $R=0.9\%$.
	
	At small $\bar n$ and small $\sigma$ not tapping off at all is optimal, since the light removed from the output costs more than the correction gains. This happens for $\bar n\lesssim200$ at $\sigma=0.2$ and $\bar n \lesssim2000$ at $\sigma=0.1$ (lower panel of Fig.~\ref{fig:combined-R-chi-G-results} (b)). Equation~\eqref{eq:Gwiener} decreases away from $R=0$ only if $(1-1/N)\sigma^{2}a>1$, that is, for
		\begin{equation}
			\bar n>\bar n_{\rm th}=\frac{e^{\sigma^{2}}}{4(1-1/N)\,\sigma^{4}},
			\label{eq:nth}
		\end{equation}
		which gives $\bar n_{\rm th}\simeq170$ at $\sigma=0.2$ and $\bar n_{\rm th}\simeq2600$ at $\sigma=0.1$ for $N=50$. The exact evaluation places the onset at $\sigma=0.2$ between $\bar n=160$ and $\bar n=200$. Just above this threshold $R_{\rm opt}$ rises from zero, giving the low-lying points at small $\sigma$ in Fig.~\ref{fig:combined-R-chi-G-results}(a).
	For $\bar n\gtrsim10^{8}$ the efficiency depends only on the product, $\chi\tau R\bar n$, shown in Fig.~\ref{fig:combined-R-chi-G-results}(b) relative to the linear cancellation condition $1/(2R_{\rm opt}\bar n)$. At large $\bar n$ this ratio saturates at $\approx e^{\sigma^{2}/2}$ ($1.13$ at $\sigma=0.5$, $1.69$ at $\sigma=1$, against $e^{1/2}=1.65$).
	Cancelling the same phase error with a weaker signal needs a correspondingly stronger interaction,
	$
	(\chi \tau)_{\rm opt}\simeq \frac{1}{2R_{\rm opt}\bar n\,|\mu_\psi|}=\frac{e^{\sigma^{2}/2}}{2R_{\rm opt}\bar n}
	$
	which is the saturation value observed.
	At small $\bar n$ the ratio falls below unity ($0.58$ at $\sigma=0.2$, $\bar n=10^{3}$), since the error signal is dominated by the ancilla's shot noise, and a weaker correction avoids amplifying that noise into the output phase. Equation~\eqref{eq:Ropt_wiener} predicts this reduction: the ratio equals $c_{\rm opt}e^{\sigma^{2}/2}$, which is $0.60$ at this point.

	Figure~\ref{fig:combined-R-chi-G-results}(c) shows the deficit $G$ versus $\sigma$ for optimal correction parameter. The data show three different regimes. In each regime we fit $G\propto\sigma^{p}$ (inset) to the data.
	Below a threshold in $\sigma$ that decreases with $\bar n$, $R_{\rm opt}=0$. In this regime, no correction is applied and 
	$G$ equals the direct-combining deficit (Eq.~\eqref{eq:deficit}), independent of $\bar n$ ($p=2$). 
	Correction becomes useful once it can lower $G$ below this value.
	The optimum then moves to $R_{\rm opt}>0$ and $G$ becomes nearly independent of $\sigma$ ($p\lesssim0.5$). The level of this plateau is set by the trade-off between tapped power and shot-noise-limited phase estimation; it decreases with $\bar n$, so the plateau begins at smaller $\sigma$ for brighter inputs. 
	At larger $\sigma$ the curves leave the plateau and merge onto a single $\bar n$-independent line,
	$G\simeq(1-1/N)\sigma^{4}/2$ with $p=3.8$--$4$ for $0.05\le\sigma\le0.2$, which confirms the analytical derivation given in
	Eq.~\eqref{eq:Ginfinity}. Here measurement noise no longer limits the correction and what remains is the higher-order phase error, of order $\sigma^{4}$, that a correction linear in the ancillary intensity cannot remove {with the $\pi/2$ shift}.
	
	Figure~\ref{fig:combined-R-chi-G-results}(d) shows the same behaviour in terms of the efficiency
	$\eta$ as a function of $\bar n$ and $\sigma$. Direct {combining} efficiency (dashed) does not depend on $\bar n$, so its contours are horizontal. At small $\bar n$ the corrected contours (solid) start on the direct ones, since there no tap is optimal. With increasing $\bar n$ they move to larger $\sigma$, because the ancilla resolves the phase errors better, and they saturate for $\bar n \gtrsim10^{7}$. 
	This saturation corresponds to the $\bar n$-independent line of Fig~\ref{fig:combined-R-chi-G-results}(c). With $\eta \simeq 1-G$ and $G\simeq (1-1/N)\sigma^{4}/2$, an efficiency of $0.99$ is reached up to $\sigma\approx0.38$, compared with $\sigma\approx0.10$ for direct combining. Likewise, $\eta=0.9$ extends from $\sigma\approx0.33$ to $\sigma\approx0.73$. 
	Correction thus tolerates roughly two to four times larger phase noise for the same efficiency.
	
	\subsection*{Choice of the phase shift in the sensor}
	
	With a shift $\theta$ on the collective mode, the tapped fields after Stage~II are $\hat b_j^{(2)}=\hat b_j^{(1)}+\frac{e^{i\theta}-1}{N}\sum_m\hat b_m^{(1)}$. Choosing the global phase so that $\mu_\psi$ is real,
		\begin{equation}
			n^{(0)}_{b,j}=R\bar n\Bigl\{1+2|\mu_\psi|^{2}(1-\cos\theta)+2|\mu_\psi|\bigl[\sin\theta\,\sin\psi_j-(1-\cos\theta)\cos\psi_j\bigr]\Bigr\},
			\label{eq:nb_theta}
		\end{equation}
		which reduces to Eq.~\eqref{eq:n0_b} for $\theta=\pi/2$. For small phases the slope is $2R\bar n|\mu_\psi|\sin\theta$, and the quadratic term is $\tan(\theta/2)/2$ times the linear one. After linear cancellation the residual phase of each mode is $-\tan(\theta/2)\,\psi_j^{2}/2$, and the steps of the Supplementary Information give
		\begin{equation}
			G^{\bar n\to\infty}(\theta)=\Bigl(1-\frac1N\Bigr)\tan^{2}\frac{\theta}{2}\;\frac{\sigma^{4}}{2}+\mathcal O(\sigma^{6}).
			\label{eq:Gtheta}
		\end{equation}
		The $\sigma^{4}/2$ floor of Eq.~\eqref{eq:Ginfinity} is therefore set by the choice $\theta=\pi/2$. A smaller shift lowers it at the price of a weaker slope. Since $n^{(0)}_{b,j}\simeq R\bar n$ for any $\theta$ at small phases, the shot-noise part of the residual phase variance grows as $1/\sin^{2}\theta$, and the best shift depends on $\bar n$. For $N=50$ and $\sigma=0.3$, with $R$ and $\chi\tau$ optimized for each $\theta$, $\theta=\pi/2$ is still close to optimal at $\bar n=10^{4}$ ($G=1.4\times10^{-2}$). At $\bar n=10^{6}$, $\theta=\pi/4$ halves the deficit ($2.3\times10^{-3}$ against $4.8\times10^{-3}$), and at $\bar n=10^{8}$, $\theta=\pi/6$ lowers it six times ($6.3\times10^{-4}$ against $3.9\times10^{-3}$). The shift should thus be optimized together with $R$ and $\chi\tau$.
	
	\subsection*{Self-phase modulation of the signal}
	
	{The Hamiltonian $\hat H_{\rm K}$ keeps only the cross term. In a $\chi^{(3)}$ medium the strong signal also modulates its own phase, $\hat H_{\rm SPM}=\hbar\frac{\kappa\chi}{2}\sum_j\hat a_j^{(1)\dagger 2}\hat a_j^{(1)2}$, with $\kappa=1/2$ for co-polarized fields and $\kappa=3/2$ for orthogonal linear polarizations in an isotropic medium. Because the signal photon number is conserved, the mean signal amplitude acquires the factor $F=\exp[T\bar n(e^{-i\kappa\chi\tau}-1)]$, the same for all modes when the input powers are equal. Its phase drops out of the combining, but its modulus $e^{-T\bar n(1-\cos\kappa\chi\tau)}$ reduces the coherent output. Seen as phase noise, the photon-number fluctuations of the signal add a variance $(\kappa\chi\tau)^{2}T\bar n$ per mode, which is $\kappa^{2}T/R$ times the variance $(\chi\tau)^{2}R\bar n$ caused by the ancilla shot noise. For $\kappa=1/2$ and $R=1\%$ the factor is about $25$.
		
		Adding $F$ to the exact expression of Methods and reoptimizing $R$ and $\chi\tau$ for $\kappa=1/2$, the optimum for $N=50$, $\bar n=500$ and $\sigma=1$ drops from $\eta=0.716$ to $0.667$, and $R_{\rm opt}$ rises from $3.4\%$ to $8.4\%$. For $N=10$, $\bar n=10$ and $\sigma=1$ it drops from $0.536$ to $0.474$, and at $\sigma=0.2$, $\bar n=500$ tapping no longer pays off. The effect weakens for bright inputs: for $N=50$ and $\sigma=0.3$ the deficit rises from $4.7\times10^{-3}$ to $1.1\times10^{-2}$ at $\bar n=10^{6}$ and from $3.8\times10^{-3}$ to $5.4\times10^{-3}$ at $\bar n=10^{8}$.
		
		Classical power fluctuations matter more. With $\chi\tau\simeq1/(2R\bar n)$, a relative power difference $\delta P/P$ between two channels becomes a phase difference of about $\kappa T\,\delta P/(2RP)$, that is, $0.25$~rad for $\kappa=1/2$, $R=10^{-3}$ and $\delta P/P=10^{-3}$. A static mismatch can be trimmed once, but power noise on the time scale of the correction cannot.
		
		The electronic scheme has no SPM. In the all-optical scheme the signal photon number is conserved during the cross-Kerr stage, so a second section without ancilla, with a nonlinearity of opposite sign (for example, cascaded $\chi^{(2)}$) and the same $\kappa\chi\tau$, undoes the signal SPM exactly, quantum noise included.}
	
	\subsection*{{Integrated implementation}}
	
	{All four stages map onto standard photonic building blocks. Stage~I uses weak directional couplers with $R=10^{-3}$ to $10^{-2}$. The transforms of Stage~II can be realized with $N\times N$ multimode interference (MMI) couplers, which implement the discrete Fourier transform up to fixed input and output phases, or with a butterfly mesh of $2\times2$ couplers. A single thermo-optic phase shifter on the collective port sets the shift $\theta$ for all channels, so $\theta$ can be tuned on the chip. In Stage~III each ancilla joins its signal waveguide in a second, distinguishable mode, either the orthogonal polarization through a polarization splitter-rotator or the first-order mode through a mode multiplexer, and is removed again before the output MMI of Stage~IV.}
	
	{Linear cancellation fixes the nonlinear phases. With the self-phase $\phi_{\rm SPM}=\gamma P_sL_{\rm eff}$ of a signal of peak power $P_s$, the cross-phase imprinted by the ancilla is $\phi_{\rm XPM}=\gamma P_bL_{\rm eff}/\kappa$, where $L_{\rm eff}=(1-e^{-\alpha L})/\alpha$ for a waveguide of length $L$ and loss $\alpha$. Cancelling the linear term requires $\phi_{\rm XPM}\simeq e^{\sigma^{2}/2}/(2\sin\theta)$. Since $P_b\simeq(R/T)P_s$, this gives
		\begin{equation}
			\phi_{\rm SPM}\simeq\frac{\kappa T\,e^{\sigma^{2}/2}}{2R\sin\theta},\qquad
			P_s\simeq\frac{\kappa T\,e^{\sigma^{2}/2}}{2\gamma L_{\rm eff}R\sin\theta}.
			\label{eq:Pdevice}
		\end{equation}
		The self-phase of the signal depends only on $R$ and $\theta$, and is about $25$~rad for $R=1\%$ and co-polarized fields ($\kappa=1/2$). The platform enters only through $\gamma L_{\rm eff}$, which sets the peak power. Table~\ref{tab:platforms} lists two low-loss platforms. Both need watt-level peak powers per channel. With a $1$~ns response time this corresponds to $\bar n\sim10^{11}$, so quantum noise is negligible, and the deficit is set by the tap, the classical floor and the insertion loss. Silicon is excluded because two-photon absorption at $1.55~\mu$m is strong at these intensities.}
	
	\begin{table}[t]
		\centering
		\caption{{\textbf{Kerr section on two integrated platforms.} Peak power per channel from Eq.~\eqref{eq:Pdevice} for $R=1\%$, $\sigma=0.3$, $\theta=\pi/2$ and $\kappa=1/2$, and photon number per mode for a $1$~ns response time at $1.55~\mu$m.}}
		\label{tab:platforms}
		\small\setlength{\tabcolsep}{4pt}
		{\begin{tabular}{lccccccc}
				\hline
				Platform & $\gamma$ (W$^{-1}$m$^{-1}$) & Loss (dB/cm) & $L$ & $\gamma L_{\rm eff}$ (W$^{-1}$) & Ins.\ loss & $P_s$ (W) & $\bar n$\\
				\hline
				Si$_3$N$_4$ & $1$ & $0.01$ & $50$~cm & $0.47$ & $0.50$~dB & $55$ & $4\times10^{11}$\\
				AlGaAs-on-insulator & $660$ & $0.5$ & $5$~mm & $3.2$ & $0.25$~dB & $8.2$ & $6\times10^{10}$\\
				\hline
		\end{tabular}}
	\end{table}
	
	In this regime the correction pays off when
		\begin{equation}
			A+R+T\,G_{\rm floor}(\theta)<G_{\rm dir},
			\label{eq:budget}
		\end{equation}
		where $A$ is the excess insertion loss of the elements added to the signal path and $G_{\rm floor}(\theta)$ is the classical floor of Eq.~\eqref{eq:Gtheta}. As an example, take $N=16$ channels on AlGaAs-on-insulator with $L=5$~mm, $P_s=10$~W and $\sigma=0.5$, for which $G_{\rm dir}=0.207$. Equation~\eqref{eq:Pdevice} gives $R=8.8\times10^{-3}/\sin\theta$. The exact classical floor is $0.024$ at $\theta=\pi/2$, $0.011$ at $\pi/3$ and $0.0072$ at $\pi/4$, so $\theta\simeq\pi/4$ is best and $G\simeq A+0.020$. The correction therefore pays off for $A$ up to about $0.9$~dB. With $0.25$~dB in the Kerr section and $0.1$~dB in each mode multiplexer, the efficiency rises from $0.79$ to $0.88$. For $\sigma=0.3$ the same device gives $G\simeq A+0.011$ against $G_{\rm dir}=0.081$, so it needs $A\lesssim0.3$~dB. On current platforms, all-optical correction is thus worthwhile mainly for large phase noise, $\sigma\gtrsim0.4$.
	
	{The large self-phase sets the main tolerances. A differential power fluctuation $\delta P/P$ between channels changes the relative phase by $\phi_{\rm SPM}\,\delta P/P$, about $32$~rad times $\delta P/P$ in the example. Keeping this below $0.03$~rad requires $\delta P/P\lesssim10^{-3}$ on the time scale of the correction. The example also implies a signal intensity of about $6$~GW\,cm$^{-2}$ for $n_2\approx2.6\times10^{-17}$~m$^2$W$^{-1}$, at which three-photon absorption and optical damage must be checked. 
    A cascaded-$\chi^{(2)}$ section in thin-film lithium niobate can supply the opposite-sign phase needed to undo the signal SPM, but it has to match about $30$~rad to $10^{-3}$, which calls for active trimming. Static errors are easier to handle. A tap error $\delta R_j$ shifts the correction by $e^{\sigma^{2}/2}\delta R_j/(2R\sin\theta)$, that is, $8$~mrad for $\delta R_j/R=1\%$ at $\theta=\pi/4$. This offset, like phase errors in the sensor, can be calibrated once with phase shifters in the signal arms while the inputs are phased.}
	
	The electronic scheme avoids self-phase modulation and the power constraint. Thin-film lithium niobate offers low-loss electro-optic phase modulators with large bandwidth~\cite{zhu2021integrated}, and waveguide photodetectors can be integrated alongside. A detection efficiency $\eta_d$ replaces $R$ by $\eta_dR$ in the shot-noise variance, $v=e^{\sigma^{2}}/(4\eta_dR\bar n)$. The quantum trade-off of Figs.~\ref{fig:chi_T_eta_vs_N} and \ref{fig:combined-R-chi-G-results} requires shot-noise-limited detection. With a transimpedance amplifier noise of $10$~pA\,Hz$^{-1/2}$, this needs about $0.3$~mW per detector at GHz bandwidth, or $R\bar n\gtrsim2\times10^{6}$ per nanosecond. The regime $\bar n\sim10^{2}$ to $10^{6}$ therefore calls for waveguide-integrated photon counters, such as superconducting nanowire detectors, combined with the fast feed-forward developed for photonic quantum computing. The detection latency must be matched by an on-chip delay in the signal arms, whose loss counts in $A$. 
	
	\section*{Discussion}
	
	We have shown that self-referenced phase correction with tapped light is helpful under a broad range of parameters. When the phase noise is small or the beams are faint, direct combining is optimal. Above an intensity-dependent threshold for the phase noise, correction is qualitatively beneficial and changes the deficit scaling law from $\sigma^2$ to $\sigma^4$. A residual deficit remains, because a correction linear in the ancillary intensity cancels only the first-order phase error, leaving $G \simeq\frac{(1-1/N)\sigma^{4}}{2}$ for small $\sigma$ even for $\bar n\to\infty$ with the $\pi/2$ shift, and $\tan^{2}(\theta/2)$ times this value for a shift $\theta$. This limits the operating phase drifts to $\sigma < 1$. The trade-off is independent of $N$ for $N\gtrsim20$, so the scheme extrapolates to large arrays at fixed efficiency. For quantum-information photonics, this indicates that the all-optical variant, applied to bright reference light, should be considered for networks where phase drift grows with the mode number and feed-forward electronics become expensive. 
	
	The fraction of light which is split off and sent to the sensor decreases as the beams become brighter. Thus, in the high-power regime the light diverted to the sensor is negligible. This is the regime in which the initial 
	thermal and nonlinear phase disturbances are most severe, so the correction is 
	cheapest exactly where it is most needed. Here $\bar n$ counts photons in one temporal mode, set by the pulse duration or by the response time of the correction. A $1$~kW beam at $1~\mu$m carries about $5\times10^{12}$ photons per nanosecond, so in high-power combining quantum noise is negligible, only the classical floor of Eq.~\eqref{eq:Gtheta} matters, and the choice of $\theta$ is what improves the result. The trade-off with quantum noise studied here, $\bar n\sim10^{2}$ to $10^{6}$, concerns weak light, such as reference fields in photonic circuits, detected with photon counters.
	
	One important practical limitation is that the correcting phase shift provided by the optical nonlinearity has to be on the order of $\sigma$. This sets the lower limit on the nonlinear strength that must be provided by the physical platform. The cross-Kerr nonlinearity considered in this work is relatively weak in known materials, therefore, the method is best suitable for high intensities and low phase errors. One way to compensate for low nonlinearity would be to use platforms where very long interaction lengths are possible, such as highly nonlinear optical fibres or integrated AlGaAs waveguides. The variant based on photodetection and electronic feed-forward correction is not subject to this nonlinear interaction constraint, since the electronic gain can be chosen independently of the optical nonlinearity.
    As shown in the Results, integrated waveguides reach the required cross-phase only at watt-level peak powers per channel. The cross-phase per photon needed at low $\bar n$, $\chi\tau\simeq1/(2R\bar n)$ ($0.28$~rad in Fig.~\ref{fig:chi_T_eta_vs_N}(b)), is many orders of magnitude beyond available $\chi^{(3)}$ media, so the low-$\bar n$ results apply to the electronic scheme with photon counting, or to platforms with strong single-photon nonlinearities.
	
	One may ask, how the schemes perform when the inputs are not locked at all and their phases cover the full circle in phase space. In this case, the collective mode vanishes and ceases to provide a reliable phase reference. Because of that, and a non-bijective phase-to-intensity response in the auxiliary modes, efficiency stays low and does not improve as the growing average intensity.
	
	The scheme can be adapted to this case by injecting a strong reference into the common mode, and/or cascading the whole correction scheme, tapping and correcting the phases several times. In the latter case, each stage reduces the residual phase error before the next stage is applied. The number of stages required to reach a specified deficit depends on the phase distribution and the available nonlinear phase shift. 
	A few stages may be enough to bring the deficit below $10\%$. Although other methods may be more efficient, such scheme may be useful when an all-optical method is preferred.
	
	The same tapped-light sensing can also be applied to bright reference fields to stabilize larger multiport interferometers used for quantum processing. 
	Because the phase information is extracted locally from the tapped input fields, the 
	architecture does not require a separate reference beam to be distributed to every channel. Thanks to its all-optical feed-forward design, the scheme does not suffer from feedback instability loops or additional noise associated with electronic elements. It can also be easily scaled with the number of channels, which is essential for photonic quantum processing.
	
	We have shown that an all-optical self-referenced phase correction is an interesting alternative to the standard measure-and-correct methods.
	The present cross-Kerr implementation should primarily be viewed as a benchmark for the 
	attainable performance and as a design principle for future implementations.
	
	\section*{Methods}
	
	\subsection*{Direct combining}
	The input-mode operators are $\hat a_j=\alpha e^{i\psi_j}+\delta\hat a_j$ with $\ex{\delta\hat a_j}=0$, $\ex{\delta\hat a_j^\dagger\delta\hat a_k}=0$, $\ex{\delta\hat a_j\delta\hat a_k^\dagger}=\delta_{jk}$ and $\ex{\delta\hat a_j\delta\hat a_k}=0$, so that quadrature variances are $1/4$. The output mode operator $\hat a_{\rm out}=A_\psi+\delta\hat a_{\rm out}$ where $A_\psi=\alpha N^{-1/2}\sum^{N-1}_j e^{i\psi_j}$ and $\delta\hat a_{\rm out}=N^{-1/2}\sum^{N-1}_j\delta\hat a_j$. 
	For a fixed realization of classical phases,
	\begin{equation}
		\hat n_{\rm out}=\bar n\Bigl[1+\frac2N\sum_{j<k}\cos(\psi_j-\psi_k)\Bigr]+A_\psi^*\delta\hat a_{\rm out}+A_\psi\delta\hat a_{\rm out}^\dagger+\delta\hat a_{\rm out}^\dagger\delta\hat a_{\rm out}.
	\end{equation}
	
	For independent Gaussian phases with zero mean and variance $\sigma^2$, by averaging over the classical phase, i.~e., $\E_\psi[e^{i\psi_j}]=e^{-\sigma^2/2}$ and $\E_\psi[e^{i(\psi_j-\psi_k)}]=e^{-\sigma^2}$ for $j\ne k$, and using the vacuum properties $\ex{\delta\hat n_{\rm out}}=\ex{\delta\hat a_{\rm out}^\dagger\delta\hat a_{\rm out}}=0$,
	\begin{equation}
		\E_\psi\ex{\hat n_{\rm out}}=\bar n\bigl[1+(N-1)e^{-\sigma^2}\bigr]
		=\bar n\Bigl[N-(N-1)\sigma^2+\tfrac{N-1}{2}\sigma^4-\tfrac{N-1}{6}\sigma^6\Bigr]+\mathcal O(\sigma^8),
	\end{equation}
	which gives Eq.~\eqref{eq:direct}. The quantum terms do not change the mean but the output keeps its quantum fluctuations.

	The analytical expression above is written for the normally ordered physical photon number. In the truncated-Wigner simulation which is used in this work, one should note the sampled quantity 
	is instead use the symmetrically ordered squared amplitude, which leads
	\begin{equation}
		\label{Eq:symmetric_order}
		\langle |\alpha_{\rm out}|^2 \rangle_{\rm W} = \langle \hat n_{\rm out} \rangle + 1/2,
	\end{equation}
	thus the output photon number is recovered from the Wigner ensemble $\langle \hat n_{\rm out} \rangle =\langle |\alpha_{\rm out}|^2 \rangle_{\rm W} -1/2$.
	
	\subsection*{Phase-to-intensity conversion}
	With $\hat b_j=\delta\hat b_j$ (vacuum), the ancillary output of Stage~II is
	\begin{align}
		\hat b_j^{(2)}&=B_{\psi,j}+\delta\hat b_j^{(2)},\qquad
		B_{\psi,j}=i\sqrt R\,\alpha\bigl[e^{i\psi_j}+(i-1)\mu_\psi\bigr],\\
		\delta\hat b_j^{(2)}&=i\sqrt R\Bigl[\delta\hat a_j+\tfrac{i-1}{N}\sum^{N-1}_m\delta\hat a_m\Bigr]+\sqrt T\Bigl[\delta\hat b_j+\tfrac{i-1}{N}\sum^{N-1}_m\delta\hat b_m\Bigr].
	\end{align}
	The photon number is $\hat n^{(2)}_{b,j}=n^{(0)}_{b,j}+\delta\hat n_{b,j}^{(1)}+\delta\hat n_{b,j}^{(2)}$, with $n^{(0)}_{b,j}=|B_{\psi,j}|^2$ (Eq.~\eqref{eq:nb}), $\delta\hat n_{b,j}^{(1)}=B_{\psi,j}^*\delta\hat b_j^{(2)}+B_{\psi,j}\delta\hat b_j^{(2)\dagger}$ and $\delta\hat n_{b,j}^{(2)}=\delta\hat b_j^{(2)\dagger}\delta\hat b_j^{(2)}$. The exact error signal against reference mode~0 is
	\begin{equation}
		\Delta_j=R\bar n\bigl[(i-1)\mu_\psi(e^{-i\psi_j}-e^{-i\psi_0})-(i+1)\mu_\psi^*(e^{i\psi_j}-e^{i\psi_0})\bigr],
	\end{equation}
	which is real, and reduces to Eq.~\eqref{eq:error} for $\mu_\psi\simeq1$. The result does not depend on which mode is the reference except through this subtraction.
	
	\subsection*{Cross-Kerr output }
	The Heisenberg equation $\dot{\hat a}_j^{(1)}=-i\chi\hat n_{b,j}^{(2)}\hat a_j^{(1)}$ integrates to the operator phase shift given in the Results. 
	The bright output mode operator is
	\begin{equation}
		\hat a_{{\rm out},\chi}=\frac{1}{\sqrt N}\sum_je^{-i\chi\tau n^{(0)}_{b,j}}\bigl[\sqrt T\alpha e^{i\psi_j}+\sqrt T\delta\hat a_j+i\sqrt R\delta\hat b_j\bigr]e^{-i\chi\tau(\delta\hat n^{(1)}_{b,j}+\delta\hat n^{(2)}_{b,j})}.
	\end{equation}
	The classical amplitude $ a_{\mathrm{out},\chi}^{(0)} = \frac{\sqrt{T}\alpha}{\sqrt{N}}\sum_{j=0}^{N-1} \exp \left[  i\psi_j - i\chi\tau n_{b,j}^{(0)}\right]$, {leads to the classical output mean photon number} Eq.~\eqref{eq:nclassical}. The quantum correction {to the classical photon number} is $\delta\hat n_{{\rm out},\chi}=(a^{(0)}_{{\rm out},\chi})^*\hat r_\chi+a^{(0)}_{{\rm out},\chi}\hat r_\chi^\dagger+\hat r_\chi^\dagger\hat r_\chi$ with $\hat r_\chi=\hat a_{{\rm out},\chi}-a^{(0)}_{{\rm out},\chi}$. 
	\subsection*{Nonlinear phase correction using Cross-Kerr and deficit}
	The residual phase after cross-Kerr phase correction is 
	\begin{equation}
		\Delta \psi_{j,\chi} = \Delta \psi^{(0)}_{jk,\chi} - \chi\tau(\delta \hat n_{b,j}-\delta\hat n_{b,k})
	\end{equation}
	where the first term is the classical residual relative phase and the second term is the quantum part. The classical part is given as 
	\begin{equation}
		\Delta \psi^{(0)}_{jk,\chi}=(\psi_j - \psi_k) - \chi \tau (n^{(0)}_{b,j} - n^{(0)}_{b,k})
		\label{eq:classicalphase}
	\end{equation}
	is the classical residual relative phase with 
	\begin{equation}
		n^{(0)}_{b,j}=R\bar n|e^{i\psi_j} + (i-1)\mu_{\psi}|^2 = R\bar n \bigg[1+2|\mu_{\psi}|^2 +
		2|\mu_{\psi}|\bigg( \sin(\psi_j) - \cos(\psi_j)\bigg)\bigg]
		\label{eq:n0_b}
	\end{equation}
	where the global phase is chosen so that $\mu_\psi$ is real; otherwise $\psi_j$ is replaced by $\psi_j-\arg\mu_\psi$. Equation~\eqref{eq:nb_theta} gives the result for a general shift $\theta$.
	Since $n^{(0)}_{b,j}$ depends on the phase only through $\sin\psi_j-\cos\psi_j=\sqrt{2}\,\sin(\psi_j-\pi/4)$, the readout of $\psi_j$ and $3\pi/2-\psi_j$ give the same intensity, so the response is monotonic only over a window of width $\pi$, $-\pi/4<\psi_j<3\pi/4$. The window is centred at $\pi/4$, so negative phase errors fold over first. A correction that is linear in this intensity cannot reconstruct an arbitrary phase on the full circle.
	
	We quantify the deficit relative to ideal combining by normalizing  the mean output photon number by its ideal value $N\bar n$,
	\begin{equation}
		G=G^{(0)}-\frac{\E_\psi\ex{\delta\hat n_{{\rm out},\chi}}}{N\bar n},
	\end{equation}
	where $G^{(0)}$ is Eq.~\eqref{eq:Gclassical}. For $T=1$, $G|_{T=1}=(1-1/N)(1-e^{-\sigma^2})$. The improvement from tapping is $\Delta G(T)=G(1)-G(T)$, which must be positive.
	
	\subsection*{Exact mean output}
	Coherent inputs and passive optics leave all $2N$ modes in a product of coherent states before Stage~III, with amplitudes $A_j=\sqrt T\alpha e^{i\psi_j}$ for the signals and $B_{\psi,j}$ for the ancillas. The cross-Kerr unitary acts on each pair $(\hat a_j^{(1)},\hat b_j^{(2)})$ separately and conserves both photon numbers. For one realization of the phases, therefore,
		\begin{equation}
			\ex{\hat n_{{\rm out},\chi}}=\frac1N\Bigl[\Bigl|\sum_jA_jE_j\Bigr|^{2}+\sum_j|A_j|^{2}\bigl(1-|E_j|^{2}\bigr)\Bigr],\qquad
			E_j=\exp\bigl[n^{(0)}_{b,j}\bigl(e^{-i\chi\tau}-1\bigr)\bigr],
			\label{eq:exact}
		\end{equation}
		exactly, and only the classical phases have to be sampled. The modulus $|E_j|=e^{-n^{(0)}_{b,j}(1-\cos\chi\tau)}$ is the penalty from the ancilla photon-number noise, and the correction phase is $n^{(0)}_{b,j}\sin\chi\tau$. Signal SPM multiplies $E_j$ by $F_j=\exp[|A_j|^{2}(e^{-i\kappa\chi\tau}-1)]$ in both terms. Equation~\eqref{eq:exact} reproduces the truncated-Wigner efficiencies, for example $\eta=0.713$ for $N=50$, $\bar n=500$, $\sigma=1$ at $R=0.04$, and $\eta=0.528$ at the operating point of Fig.~\ref{fig:chi_T_eta_vs_N}(b), and it has no sampling noise in the quantum part.
	
	\subsection*{Truncated-Wigner simulations}
	We use the truncated-Wigner approximation for the phase-space distribution and the single-shot statistics of Fig.~\ref{fig:chi_T_eta_vs_N}(b), which Eq.~\eqref{eq:exact} does not provide, sampling vacuum fluctuations and classical phases together. All results use about $5\times 10^3$ stochastic realizations, with $\chi\tau$ and $T$ optimized at each parameter point, unless stated otherwise. 
	
	Operators are replaced by complex amplitudes, $\hat a_j^{(1)}\to\alpha_j^{(1)}$ and $\hat b_j^{(2)}\to\beta_j^{(2)}$, with
	$\dot\alpha_j^{(1)}=-i\chi|\beta_j^{(2)}|^2\alpha_j^{(1)}$ and $\dot\beta_j^{(2)}=-i\chi|\alpha_j^{(1)}|^2\beta_j^{(2)}$. {Since $|\alpha_j^{(1)}|^2$ and $|\beta_j^{(2)}|^2$ are conserved, the solution is exact, $\alpha_j^{(1)}(\tau) = \alpha_j^{(1)}(0) e^{-i\chi\tau|\beta_j^{(2)}|^2},$
		and no integration is required}. Initial amplitudes of all input and vacuum modes are drawn from Gaussians centered on the classical amplitudes with variance $1/4$ per quadrature. For the Kerr step the approximation is not exact: averaging $e^{-i\chi\tau|\beta|^{2}}$ over the Wigner function of a coherent state gives an extra amplitude factor $(1+\chi^{2}\tau^{2}/4)^{-1/2}$ per mode, about $1\%$ at $\chi\tau=0.28$ and negligible for large $\bar n$.
	Averages use about $5 \times 10^3$ realizations, sampling classical phases and vacuum fluctuations together; the same ensemble is reused across the scan in $T$ and $\chi\tau$. Quadrature variances come from the sample covariance of the output field.

	\section*{Data availability}
	
	There are no experimental data associated with this work. 	
	
	\section*{Acknowledgements}
	We thank Vitaly Martynov and Alexey V. Andrianov for helpful discussions throughout this project.
	
	\section*{Author contributions}
	G.L. conceived the idea and supervised the project. M.S.N. developed the theory, performed the analytical calculations and numerical simulation, analysed the results in discussion with N.K. and L.L.S.-S. All authors wrote and reviewed the manuscript together.
	
	\section*{Competing interests}
	The authors declare no competing interests.
	
	
	\clearpage
	\section*{Supplementary Information}
	
	We start with the Eq.~\eqref{eq:Gclassical}, since in the limit of large $\bar n$, the quantum
	noise can be ignored. As $\bar n\to\infty$, $R_{\rm opt}\to0$ and $T\to1$, so that
	\begin{equation}
		G^{\bar n \xrightarrow{} \infty} = \frac{4}{N^2} \sum_{j<k} \mathbb{E}\bigg[\sin^2\big(\Delta \psi/2\big)\bigg],
		\label{G:resinfinity2}
	\end{equation}
	using Eqs.~\eqref{eq:classicalphase} and \eqref{eq:n0_b}, and choosing the global phase so that $\mu_\psi$ is real, the constant terms cancel in the difference of ancillary photon numbers, giving
	\begin{equation}
		n^{(0)}_{b,j} - n^{(0)}_{b,k} = 2R\bar n|\mu_{\psi}|\Bigl[\bigl(\sin\psi_j - \cos\psi_j\bigr)
			- \bigl( \sin\psi_k -\cos\psi_k\bigr)\Bigr].
	\end{equation}
	We define $k=2R\bar n|\mu_\psi|\chi\tau$ and $f(\psi) = \psi - k(\sin(\psi) -\cos(\psi))$, thus $\Delta \psi_{j,k} = f(\psi_j) - f(\psi_k)$. By using Taylor expansion for the $(\sin(\psi) -\cos(\psi))$ term and keep the terms up to second order, we have, for $k=1$,
	\begin{equation}
		\Delta \psi_{j,k} =-\tfrac12\bigl(\psi^2_j - \psi^2_k\bigr)+\mathcal O(\psi^{3}).
	\end{equation}
	using $\sin^2(\Delta \psi/2) = \Delta \psi^2/4$ and the fact that the number of pairs is $\sum_{j<k}1  = \frac{N(N-1)}{2}$,
	and plugging it in \eqref{G:resinfinity2}, we have
	\begin{equation}
		G^{\bar n \xrightarrow{} \infty} = \frac{N(N-1)}{2N^2}\sigma^4+\mathcal O(\sigma^{6}),
	\end{equation}
	where $\mathbb{E}(\psi_j^2) = \sigma^2$ and $\mathbb{E}(\psi^4_j) =3\sigma^4$ are used, so that $\E[(\psi_j^2-\psi_k^2)^2]=4\sigma^4$ for $j\neq k$. The cubic terms of $f$ do not contribute at order $\sigma^4$, because their cross term with the quadratic one contains only odd moments, so the next correction is of order $\sigma^6$. Keeping $k$ free, the linear residual $(1-k)(\psi_j-\psi_k)$ adds $2(1-k)^2\sigma^2$ to $\E[\Delta\psi_{j,k}^2]$ and the mixed terms are proportional to $(1-k)$, so $k=1$ is optimal at this order.
		
		For a general shift $\theta$, Eq.~\eqref{eq:nb_theta} gives the correction phase $\chi\tau n^{(0)}_{b,j}=\text{const}+k\bigl[\sin\theta\,\sin\psi_j-(1-\cos\theta)\cos\psi_j\bigr]$. Expanding to second order and setting $k\sin\theta=1$ leaves $f(\psi)=\text{const}-\tan(\theta/2)\,\psi^{2}/2+\mathcal O(\psi^{3})$, and the same steps give Eq.~\eqref{eq:Gtheta}.
	

\end{document}